\documentclass[11pt]{article}
\usepackage{geometry}
\usepackage{authblk}
\usepackage{latexsym,amsmath,amsfonts,amssymb,amsbsy,amsopn,amstext,amsthm}
\usepackage[mathscr]{eucal}
\usepackage{bm,mathrsfs}
\usepackage{enumerate}
\usepackage{url}

\newtheorem{assum}{Assumption}
\newtheorem{thm}{Theorem}
\newtheorem{lem}{Lemma}

\newtheorem{rem}{Remark}
\newtheorem{defn}{Definition}

\renewenvironment{proof}[1][Proof]{\noindent\textit{#1.} }{\hfill $\square$\medskip}

\providecommand{\keywords}[1]
{
	\small
	\textbf{\textit{Keywords---}} #1
}

\begin{document}

\title{\textbf{Asymptotic Properties of Least-Squares Estimators for ARX($\infty$) Models under Relaxed Noise Moment Conditions}}
\author{Zichen Liu, Di Wang, and Biqiang Mu}
\affil{State Key Laboratory of Mathematical Sciences, Academy of Mathematics and Systems Science, Chinese Academy of Sciences, Beijing, 100190, China\\
    \texttt{(liuzichen@amss.ac.cn;
wangdi24@amss.ac.cn; bqmu@amss.ac.cn)}}
\date{}
\maketitle

\begin{abstract}
The infinite-order autoregressive model with exogenous inputs (ARX($\infty$) model) is an important model class in linear system identification. Its estimation also constitutes a key step in several model reduction methods for Box--Jenkins system identification that are designed to circumvent the nonconvex optimization inherent in the prediction error method.
A common approach to estimating an ARX($\infty$) model is to fit an ARX model of order $m$ to $n$ data points by least squares (LS), with $m$ increasing with $n$.
Existing almost sure convergence analyses typically rely on fourth- or higher-order noise moment conditions or impose additional restrictions on the almost sure growth of the noise sequence.
In this paper, using the block martingale small-ball   technique, we establish convergence in probability and characterize the convergence rate of the LS estimator under both open-loop and closed-loop settings. Under suitable stability and excitation conditions, our analysis requires only uniformly bounded conditional moments of order $2+\delta$ for the noise and reference-signal innovations, where $\delta>0$ can be arbitrarily small.
 
\end{abstract}


\section{Introduction}
The infinite-order autoregressive model with exogenous inputs (ARX($\infty$) model) expresses the current output of a system as a linear combination of its past outputs and inputs, together with an additive noise term.
The model is sufficiently general to avoid imposing a potentially restrictive finite-order ARX structure \cite{Guo1990,Chen1991,Ljung1992}.
Since ARX models are linear in their parameters, an ARX($\infty$) model can be approximated by fitting a high-order ARX model via  LS.
This entails a convex optimization problem, is computationally efficient, and is applicable to both open-loop and closed-loop data under appropriate conditions \cite{Guo1990,Ljung1992}, \cite[Section 4.2]{Ljung1999}.

Estimation of an ARX($\infty$) model also serves as the first and key step in several model reduction methods for Box--Jenkins system identification that are designed to circumvent the nonconvex optimization problem inherent in the prediction error method  \cite{Ljung1999}.
Examples include the Box--Jenkins Steiglitz--McBride method \cite{Zhu2016}, the model reduction Steiglitz--McBride method \cite{Everitt2018}, the weighted null-space fitting method \cite{Galrinho2019}, and the sequential submodel decoupling Gauss--Newton method \cite{mu2026}.
These methods first estimate a high-order approximation of an equivalent ARX($\infty$) model and subsequently reduce it to the parametric model of interest.
Consequently, their asymptotic properties depend critically on the convergence properties of the initial LS estimator.

The asymptotic properties of the LS estimator for the ARX($\infty$) model have been extensively investigated \cite{Guo1990,Chen1991,Ljung1992}.
In particular, \cite{Guo1990} and \cite{Chen1991} considered multivariable ARX($\infty$) models that are not necessarily stable or stationary, and derived almost sure error bounds for the estimated transfer functions in terms of the smallest eigenvalue of the sample covariance matrix of the regressors.
Theorem 2.1 of \cite{Guo1990} requires a uniformly bounded conditional fourth moment of the noise, together with an almost sure bound on its sample-path growth, whereas Theorem 2.2 of \cite{Guo1990} requires  a uniformly bounded unconditional fourth moment weighted by a logarithmic factor.
Theorem 9.1 of \cite{Chen1991} relaxes the conditional 
fourth-order moment condition to a uniformly bounded 
conditional second moment but retains an almost sure 
growth condition on the noise.
Under persistent excitation and appropriate control 
of the truncation error, a uniformly bounded conditional 
noise moment of order $2+\delta$ for an arbitrarily small 
$\delta>0$, without further restrictions on the sample-path 
growth of the noise, is insufficient in general to deduce 
consistency from the resulting error bound.
On the other hand, \cite{Ljung1992} established almost sure convergence, convergence in mean, and asymptotic normality of the estimated transfer functions, requiring a finite noise moment of order greater than four for almost sure convergence \cite[Theorem 3.1]{Ljung1992}, and a finite eighth moment for convergence in mean and asymptotic normality \cite[Theorems 3.2 and 3.3]{Ljung1992}.

Thus, classical almost sure convergence analyses typically rely on fourth- or higher-order moment conditions or impose additional restrictions on the almost sure growth of the noise.
In particular, the fourth-order moment assumptions preclude noise distributions with finite variance but infinite fourth moment, such as Student's $t$ distributions with degrees of freedom in $(2,4]$.

For the asymptotic analysis of model reduction methods for Box--Jenkins models, convergence in probability of the initial LS estimator at a sufficiently fast rate is often sufficient to establish asymptotic efficiency of the resulting estimators.
This observation motivates us to investigate whether the convergence rate of the LS estimator can be established in probability under   weaker noise moment conditions.
A central technical challenge is to establish a positive lower bound on the smallest eigenvalue of the sample covariance matrix of the regressors, uniformly with respect to the increasing truncation order.
To address this challenge, we employ the  block martingale small-ball (BMSB) technique rather than relying on an almost sure convergence analysis of the sample covariance matrix.
Under suitable stability and excitation conditions, we show that the smallest eigenvalue is bounded away from zero, with probability tending to one, when both the noise and the reference-signal innovations have uniformly bounded conditional moments of order $2+\delta$ for an arbitrarily small $\delta>0$.
Building on this result, we establish consistency in probability and a convergence rate.

The rest of the paper is organized as follows.
Section 2 introduces the ARX($\infty$) model and the assumptions.
Section 3 presents the LS estimator and establishes its asymptotic properties, and Section 4 concludes the paper.
The proofs are deferred to the appendices: Appendix A contains the proofs of the main results, Appendix B presents the supporting lemmas, and Appendix C collects auxiliary results.

\textbf{Notation.}
We use the following notation throughout the paper.
For a real vector or matrix $M$, $M^T$ denotes its transpose; for a complex one, $M^*$ denotes its conjugate transpose.
The Euclidean norm of a vector and the spectral norm of a matrix are both denoted by $\|\cdot\|$.
For a power series $A(q)=\sum_{\ell=0}^{\infty}A_\ell q^{-\ell}$ with scalar or matrix coefficients, we define $\|A\|_1\triangleq\sum_{\ell=0}^{\infty}\|A_\ell\|$.
For a Hermitian matrix $M$, $\lambda_{\min}(M)$ denotes its smallest eigenvalue.
The unit sphere in $\mathbb{R}^D$ is denoted by $\mathbb{S}^{D-1}$, $\lfloor\cdot\rfloor$ denotes the integer part of a real number, $\mathbf{1}_E$ denotes the indicator function of an event $E$, and $\mathrm{i}$ denotes the imaginary unit.
The symbols $\mathbb{P}$ and $\mathbb{E}$ denote probability and expectation, respectively, while $\mathbb{E}[\,\cdot\mid\mathcal{H}]$ and $\mathbb{P}(\,\cdot\mid\mathcal{H})$ denote conditional expectation and conditional probability given a $\sigma$-algebra $\mathcal{H}$.
For a sequence of random variables $\{X_n\}$ and a sequence of positive numbers $\{r_n\}$, we write $X_n=O_p(r_n)$ if $\lim_{\Lambda\rightarrow\infty}\limsup_{n\rightarrow\infty}\mathbb{P}(|X_n|>\Lambda r_n)=0$.
Throughout the paper, $c$ and $C$ denote generic positive constants that do not depend on $n$ or $m$; $c$ is used in lower bounds and $C$ in upper bounds, and their values may change from one occurrence to another.

\section{Problem formulation}

In this section, we formulate the ARX($\infty$) identification problem and state the assumptions on the model.

\subsection{ARX($\infty$) models}

Consider the single-input single-output ARX($\infty$) model
\begin{subequations}\label{arx}
    \begin{align}
        &V^o(q)y(t)=W^o(q)u(t)+\varepsilon(t), \qquad t=1,2,\cdots,\\
        &V^o(q)=1+\sum_{k=1}^\infty v_k^o q^{-k},\qquad W^o(q)=\sum_{k=1}^\infty w_k^o q^{-k},
    \end{align}
\end{subequations}
where $y(t)\in\mathbb{R}$, $u(t)\in\mathbb{R}$, and $\varepsilon(t)\in\mathbb{R}$ are the output, input, and noise, respectively, and $q^{-1}$ is the backward shift operator, i.e., $q^{-1}u(t)=u(t-1)$.
Unlike \cite{Ljung1992}, we do not impose the weighted summability conditions $\sum_{k=1}^\infty \sqrt{k}|v_k^o|<\infty$ and $\sum_{k=1}^\infty \sqrt{k}|w_k^o|<\infty$.

The input is generated by
\begin{align}\label{eq:input}
    u(t)=-K(q)y(t)+r(t),
\end{align}
where $K(q)$ is the feedback filter and $r(t)$ is a reference signal generated by filtering the innovation sequence $\{\nu(t)\}$ through $L(q)$, i.e., $$r(t)=L(q)\nu(t).$$
The open-loop case corresponds to $K(q)=0$.
For simplicity, all signals are assumed to be zero for $t\leq0$.

We collect the true coefficients of the ARX($\infty$) model as
\begin{align*}
    \theta^{vw,o}\triangleq
    \big((v_k^o)_{k\geq1},(w_k^o)_{k\geq1}\big)
    \in\ell_2\oplus\ell_2,
\end{align*}
where the norm on $\ell_2\oplus\ell_2$ is defined by
$\|(a,b)\|^2=\sum_{k=1}^{\infty}(|a_k|^2+|b_k|^2)$.
Membership in this space follows from the stability assumption below.
Our objective is to estimate $\theta^{vw,o}$ using the $n$ input--output pairs $\{u(t),y(t)\}_{t=1}^{n}$.

\subsection{Assumptions}
In this subsection, we state the assumptions on the model.

\begin{defn}
    A scalar power series $P(q)=\sum_{k=0}^\infty p_kq^{-k}$ is called stable if $\sum_{k=0}^\infty |p_k|<\infty$.
\end{defn}

\begin{assum}[Stability]\label{assum_sys}
    The polynomials $V^o(q)$ and $W^o(q)$ are stable.
\end{assum}
Since $V^o(q)$ has leading coefficient one and $W^o(q)$ is strictly causal, the filter $V^o(q)+W^o(q)K(q)$ has leading coefficient one and hence admits a causal formal inverse, which we denote by
\begin{align}\label{eq:S}
    S(q)\triangleq\big[V^o(q)+W^o(q)K(q)\big]^{-1}.
\end{align}

Let $\mathcal{G}_t\triangleq\sigma\{\nu(s),\varepsilon(s):1\leq s\leq t\}$ for $t\geq1$ be the $\sigma$-algebra generated by the sequences $\{\nu(t)\}$ and $\{\varepsilon(t)\}$ up to time $t$, and let $\mathcal{G}_0$ be the trivial $\sigma$-algebra.
\begin{assum}[Input]\label{assum_u}
    \begin{enumerate}[(i)]
        \item The polynomials $K(q)$, $L(q)$, and $S(q)$ are stable, and $L(e^{\mathrm{i}\omega})\neq0$ for all $\omega\in[-\pi,\pi]$.
        \item There exist constants $\sigma_\nu>0$, $\delta>0$, and $C<\infty$ such that, for all $t\geq1$, the following hold almost surely:
              \begin{align*}
                  \mathbb{E}\big[\nu(t)\mid\mathcal{G}_{t-1}\big]=0,\qquad
                  \mathbb{E}\big[\nu(t)^2\mid\mathcal{G}_{t-1}\big]\geq\sigma_\nu^2,\qquad
                  \mathbb{E}\big[|\nu(t)|^{2+\delta}\mid\mathcal{G}_{t-1}\big]\leq C .
              \end{align*}
    \end{enumerate}
\end{assum}

\begin{assum}[Noise]\label{assum_e}
    There exist constants $\sigma>0$ and $C<\infty$ such that, for the same constant $\delta>0$ as in Assumption \ref{assum_u} and all $t\geq1$, the following hold almost surely:
    \begin{align*}
        \mathbb{E}\big[\varepsilon(t)\mid\mathcal{G}_{t-1}\big]=0,\quad
        \mathbb{E}\big[\varepsilon(t)^2\mid\mathcal{G}_{t-1}\big]=\sigma^2,\quad
        \mathbb{E}\big[|\varepsilon(t)|^{2+\delta}\mid\mathcal{G}_{t-1}\big]\leq C,\quad
        \mathbb{E}\big[\nu(t)\varepsilon(t)\mid\mathcal{G}_{t-1}\big]=0 .
    \end{align*}
\end{assum}

\begin{rem}\label{rem:assumptions}
    Assumption \ref{assum_sys} ensures absolute summability of the ARX($\infty$) coefficients.
    In Assumption \ref{assum_u}(i), the stability of $S(q)$ guarantees closed-loop stability; in the open-loop case, $S(q)=1/V^o(q)$, which requires the noise filter of the system to be stable.
    The nonvanishing condition on $L(e^{\mathrm{i}\omega})$ ensures that the reference signal excites all frequencies.
    Assumptions \ref{assum_u}(ii) and \ref{assum_e} imply that  $\{\nu(t)\}$ and $\{\varepsilon(t)\}$  are conditionally uncorrelated martingale difference sequences with respect to the filtration $\mathcal G_t$.
In particular, the system noise is not required to possess a finite fourth moment.
Moreover, unlike \cite[U1(i)]{Ljung1992}, we do not require the reference signal $\{r(t)\}$ to be uniformly bounded.
Instead, we impose only uniformly bounded conditional moments of order $2+\delta$ on both the reference-signal innovation and noise sequences $\{\nu(t)\}$ and $\{\varepsilon(t)\}$, where $\delta>0$ can be arbitrarily small.
\end{rem}

\section{Least-squares estimation and its asymptotic properties}

In this section, we present the LS estimator of the ARX($\infty$) coefficients and establish its convergence rate in probability under the conditional moment assumptions stated above.

\subsection{Least-squares estimator}

Since the ARX($\infty$) parameter consists of infinitely many coefficients, it cannot in general be uniquely recovered from finitely many measurements.
In view of the absolute summability of the coefficients of $V^o(q)$ and $W^o(q)$, we approximate the original model by a high-order ARX model and explicitly account for the resulting truncation error.

Collect the first $m$ coefficients of $V^o(q)$ and $W^o(q)$ in the $2m$-dimensional parameter vector
\begin{align*}
\theta_m^{vw,o}\triangleq[v_1^o,\cdots,v_m^o,w_1^o,\cdots,w_m^o]^T.
\end{align*}
With the regressor $\varphi_m(t)\triangleq[-y(t-1),\cdots,-y(t-m),u(t-1),\cdots,u(t-m)]^T\in\mathbb{R}^{2m}$, we rewrite the ARX($\infty$) model \eqref{arx} in the regression form
\begin{align}\label{eq:trunc}
    y(t)=\varphi_m(t)^T\theta_m^{vw,o}+\eta_m(t)+\varepsilon(t),~~
    \eta_m(t)\triangleq-\sum_{k=m+1}^{\infty}v_k^oy(t-k)+\sum_{k=m+1}^{\infty}w_k^ou(t-k),
\end{align}
where $\eta_m(t)$ is the truncation error.
The LS estimator of $\theta^{vw,o}$ is obtained by estimating the $2m$ retained coefficients and setting all remaining coefficients to zero:
\begin{subequations}\label{eq:ls}
    \begin{align}
   \widehat{\theta}_n^{vw}\triangleq 
    \big[[\widehat{v}_1,\cdots,\widehat{v}_m,0,0,\cdots],[\widehat{w}_1,\cdots,\widehat{w}_m,0,0,\cdots]\big]^T,
\end{align}
where
\begin{align} 
    \widehat{\theta}_{n,m}^{vw}\triangleq R_n^{\dagger}\left(\frac1n\sum_{t=1}^{n}\varphi_m(t)y(t)\right)=[(\widehat{\theta}_{n,m}^{v})^T,(\widehat{\theta}_{n,m}^{w})^T]^T,
~~R_n\triangleq\frac1n\sum_{t=1}^{n}\varphi_m(t)\varphi_m(t)^T,
\end{align}
\end{subequations}
where $\widehat{\theta}_{n,m}^v=[\widehat v_1,\cdots,\widehat v_m]^T$, $\widehat{\theta}_{n,m}^w=[\widehat w_1,\cdots,\widehat w_m]^T$, and $R_n^{\dagger}$ denotes the Moore--Penrose pseudoinverse of $R_n$.

\subsection{Convergence rate}

We first establish a lower bound on the smallest eigenvalue of the sample covariance matrix  $R_n$ that is uniform with respect to the increasing truncation order $m$. We then derive the convergence rate of the LS estimator.

\begin{lem}\label{lem:pe}
   Consider the ARX($\infty$) model \eqref{arx}.
 Suppose that Assumptions \ref{assum_sys}--\ref{assum_e} hold. Let $m\rightarrow\infty$ and  $m^2\log m/n\rightarrow0$ as $n\rightarrow\infty$.
    Then there exists a constant $\lambda_0>0$, independent of $n$ and $m$, such that
    \begin{align*}
        \lim_{n\rightarrow\infty}\mathbb{P}\big(\lambda_{\min}(R_n)\geq \lambda_0\big)=1 .
    \end{align*}
\end{lem}

Lemma \ref{lem:pe} establishes persistence of excitation in probability, with an excitation level independent of the truncation order $m$ in the stated growth regime.
Building on this property, the next theorem establishes the convergence rate of the LS estimator.

\begin{thm}\label{thm:rate}
Consider the ARX($\infty$) model \eqref{arx}.
    Suppose that Assumptions \ref{assum_sys}--\ref{assum_e} hold. Let $m\rightarrow\infty$ and  $m^2\log m/n\rightarrow0$ as $n\rightarrow\infty$.
    Then the LS estimator \eqref{eq:ls} satisfies
    \begin{align*}
    \|\widehat{\theta}_n^{vw}-\theta^{vw,o}\|=O_p(\kappa_n),~~
        \big\|\widehat{\theta}_{n,m}^{vw}-\theta_m^{vw,o}\big\|=O_p(\kappa_n),
    \end{align*}
    where 
    \begin{align*}
              \kappa_n\triangleq\sqrt{\frac{m}{n}}+\sqrt{\sum_{k=m+1}^{\infty}\big(|v_k^o|^2+|w_k^o|^2\big)}\leq \sqrt{\frac{m}{n}}+\sum_{k=m+1}^{\infty}(|v_k^o|+|w_k^o|).  
    \end{align*}
If, in addition, there exists a constant $0<\xi<1$ such that  $|v_k^o|=O(\xi^k)$ and $|w_k^o|=O(\xi^k)$, and $m\geq -\log n/(2\log\xi)$, then 
\begin{align*}
    \|\widehat{\theta}_n^{vw}-\theta^{vw,o}\|=O_p\left(\sqrt{\frac{m}{n}}\right),~~
        \big\|\widehat{\theta}_{n,m}^{vw}-\theta_m^{vw,o}\big\|=O_p\left(\sqrt{\frac{m}{n}}\right).
    \end{align*}
\end{thm}

In Theorem \ref{thm:rate}, the first term of $\kappa_n$ reflects the stochastic estimation error associated with estimating $2m$ coefficients from $n$ data points, whereas the second term measures the truncation error in the coefficient sequence.
Since $m/n\to0$ and the true coefficients are square summable, $\kappa_n\to0$ as $n\to\infty$, implying consistency in probability of the LS estimator.
Under the additional exponential decay and truncation-order conditions, the tail satisfies
\begin{align*}
    \sqrt{\sum_{k=m+1}^{\infty}\big(|v_k^o|^2+|w_k^o|^2\big)}
    =O(\xi^m)=O(n^{-1/2}),
\end{align*}
and hence the convergence rates can be sharpened to $O_p(\sqrt{m/n})$.
In particular, the possible fastest rate can reach 
\begin{align*}
O_p\left(\sqrt{\frac{\log n}{n}}\right)
\end{align*}
for $m= c \log n$ with $c\geq -1/(2\log\xi)$.

The proofs of Lemma \ref{lem:pe} and Theorem \ref{thm:rate} are given in Appendix A.

\begin{rem}\label{rem:compare}
    In \cite[Theorem 5.1 and Lemma 5.1]{Ljung1992}, the coefficient estimates are shown to converge almost surely at a rate consisting of the stochastic term $\sqrt{m\log n/n}$ and a truncation term, under a finite noise moment of order greater than four and $m^2\log n/n\to0$.
    By focusing instead on convergence in probability, Theorem \ref{thm:rate} relaxes the noise moment requirement to a uniformly bounded conditional moment of order $2+\delta$ for an arbitrarily small $\delta>0$, and avoids an additional logarithmic factor in the stochastic estimation term.
    In contrast to \cite[Theorem 2.1]{Guo1990} and \cite[Theorem 9.1]{Chen1991}, no separate almost sure growth condition on the noise sequence is imposed.
    These comparisons concern different modes of convergence; the rate in probability in Theorem \ref{thm:rate} does not imply the corresponding almost sure rate.
\end{rem}

\begin{rem}\label{rem:growth}
    In Theorem \ref{thm:rate}, $\kappa_n$ characterizes the convergence rate, whereas $m^2\log m/n\to0$ is a sufficient growth condition used to ensure that $\lambda_{\min}(R_n)$ is bounded away from zero with probability tending to one.
    The latter condition is stronger than the requirement $m/n\to0$ needed for $\kappa_n\to0$ when $m\to\infty$.
    The distinction arises because establishing a uniform lower bound on the sample covariance matrix is separate from bounding the estimation and truncation errors.
    In particular, consecutive regressors share $m-1$ of their $m$ lagged input--output pairs, which motivates a blockwise analysis on the scale of $m$ observations.
    Heuristically, the number of such blocks is of order $n/m$ and must be sufficiently large relative to the regressor dimension $2m$ for the present argument.
    This interpretation does not assert independence of the blocks or necessity of the stated growth condition.
\end{rem}

\section{Conclusion}

In this paper, we have established consistency in probability and characterized the convergence rate of the LS estimator of ARX($\infty$) models under both open-loop and closed-loop settings, requiring uniformly bounded conditional moments of order $2+\delta$ for an arbitrarily small $\delta>0$ for the system noise and the reference-signal innovations.
The key technical step is to use the BMSB technique to establish a positive lower bound on the smallest eigenvalue of the sample covariance matrix of the regressors, uniformly with respect to the increasing truncation order, with probability tending to one.
By focusing on convergence in probability, our analysis accommodates noise distributions excluded by the fourth-order moment assumptions in \cite{Guo1990,Ljung1992}, without requiring the additional almost sure growth restrictions in \cite[Theorem 9.1]{Chen1991}.
The results provide a theoretical basis for model reduction methods that rely on LS estimation of ARX($\infty$) models.
Establishing almost sure convergence rates and asymptotic normality under similarly weak moment conditions remains an interesting direction for future investigation.

\appendix
\section*{Appendix}

The Appendix is divided into three parts: Appendix A contains the proofs of Lemma \ref{lem:pe} and Theorem \ref{thm:rate}; Appendix B presents the lemmas used in these proofs; and Appendix C collects the auxiliary results.
Throughout the Appendix, the generic constants $c$ and $C$ introduced in the Notation paragraph are also independent of $t$, $s$, $h$, and $x$.
Whenever a constant $c$ or $C$ is fixed explicitly in a proof, it retains its value until the end of that proof; likewise, a constant fixed in the hypothesis of a lemma retains its value throughout that lemma and its proof.
The block length $b$ and the mesh size $\tau$ introduced below depend on $m$.

\section*{Appendix A: Proofs of main results}
\setcounter{defn}{0}
\renewcommand{\thedefn}{A\arabic{defn}}

\subsection*{A.1 Proof of Lemma \ref{lem:pe}}

Since $R_n$ is symmetric and positive semidefinite,
\begin{align*}
    \lambda_{\min}(R_n)=\min_{x\in\mathbb{S}^{2m-1}}x^TR_nx,\qquad x^TR_nx=\frac1n\sum_{t=1}^{n}\big(x^T\varphi_m(t)\big)^2 .
\end{align*}
Thus, it suffices to bound $\min\limits_{x\in\mathbb{S}^{2m-1}}x^TR_nx$ from below with probability approaching one.
We first derive a pointwise lower bound on $x^TR_nx$ for a fixed $x\in\mathbb{S}^{2m-1}$, and then extend it uniformly to all $x\in\mathbb{S}^{2m-1}$ via a covering argument.

To establish the pointwise lower bound, we introduce the BMSB technique of \cite{simchowitz2018}.

\begin{defn}(\cite[Definition 2.1]{simchowitz2018})\label{def:bmsb}
    Let $\{Z_t\}_{t\geq1}$ be a real-valued process adapted to a filtration $\{\mathcal{F}_t\}_{t\geq0}$. Let $b\geq1$ be an integer, and let $a>0$ and $0<p\leq1$.
    The process is said to satisfy the $(b,a,p)$-BMSB condition with respect to $\{\mathcal{F}_t\}_{t\geq0}$ if, for every integer $s\geq0$,
    \begin{align*}
        \frac1b\sum_{h=1}^{b}\mathbb{P}\big(|Z_{s+h}|\geq a\mid\mathcal{F}_s\big)\geq p\qquad\text{almost surely.}
    \end{align*}
\end{defn}

We begin with a fixed $x\in\mathbb{S}^{2m-1}$.
By Lemma \ref{lem:bmsb_proj}, the process $\{x^T\varphi_m(t)\}_{t\geq1}$ satisfies the $(b,a,p)$-BMSB condition with $b=2(m+\ell_0)$, where the integer $\ell_0$ is given in Lemma \ref{lem:bmsb_proj} and the constants $a$ and $p$ do not depend on $n$, $m$, or $x$.
By the definition of $x^TR_nx$ and Lemma \ref{lem:bmsb}, we have
\begin{align*}
    \mathbb{P}\Big(n\,x^TR_nx\leq\frac{a^2p^2}{8}\,b\Big\lfloor\frac{n}{b}\Big\rfloor\Big)\leq\exp\Big(-\frac{p^2}{8}\Big\lfloor\frac{n}{b}\Big\rfloor\Big).
\end{align*}
When $n\geq2b$, we have $\lfloor n/b\rfloor\geq n/b-1\geq n/(2b)$ and $b=2(m+\ell_0)\leq2(1+\ell_0)m$, which yield
\begin{align*}
    \frac{a^2p^2}{8}\,b\Big\lfloor\frac{n}{b}\Big\rfloor\geq\frac{a^2p^2}{16}\,n,
    \qquad
    \frac{p^2}{8}\Big\lfloor\frac{n}{b}\Big\rfloor\geq\frac{p^2}{16b}\,n\geq\frac{p^2}{32(1+\ell_0)}\,\frac{n}{m}.
\end{align*}
Define the positive constant $\lambda_0\triangleq\frac{a^2p^2}{32}$, independent of $n$, $m$, and $x$.
Combining the preceding bounds, for every $x\in\mathbb{S}^{2m-1}$ and all $n\geq2b$, we have
\begin{align}\label{eq:pointwise}
    \mathbb{P}\big(x^TR_nx\leq2\lambda_0\big)\leq\exp\Big(-\frac{p^2}{32(1+\ell_0)}\,\frac{n}{m}\Big).
\end{align}

Next, to pass from a fixed $x$ to all $x\in\mathbb{S}^{2m-1}$, we approximate $x^TR_nx$ using its values on a finite net of the sphere.
To this end, we introduce the notions of $\tau$-net and $\tau$-covering (see, e.g., \cite[Section 4.2]{Vershynin2018}).

\begin{defn}[$\tau$-net and $\tau$-covering]\label{def:net}
    Let $D\geq1$ be an integer and let $\tau>0$.
    A set $\mathcal{N}_\tau\subset\mathbb{S}^{D-1}$ is called a $\tau$-net of $\mathbb{S}^{D-1}$ if, for every $x\in\mathbb{S}^{D-1}$, there exists $\bar x\in\mathcal{N}_\tau$ such that $\|x-\bar x\|\leq\tau$.
    Equivalently, the closed balls of radius $\tau$ centered at the points of $\mathcal{N}_\tau$ cover $\mathbb{S}^{D-1}$, and the collection of these balls is called a $\tau$-covering of $\mathbb{S}^{D-1}$.
\end{defn}

By Cauchy--Schwarz inequality, we have $x^TR_nx\leq\frac1n\sum_{t=1}^{n}\|\varphi_m(t)\|^2$ for every $x\in\mathbb{S}^{2m-1}$, hence $\|R_n\|\leq\frac1n\sum_{t=1}^{n}\|\varphi_m(t)\|^2$.
Hence, by Lemma \ref{lem:closedloop}(iii), we have $\mathbb{E}\|R_n\|\leq Cm$ for some constant $C>0$ and all $n,m$.

For any $\gamma\in(0,1)$, let $\tau\triangleq\gamma \lambda_0/(2Cm)$, and let $\mathcal{N}_\tau\subset\mathbb{S}^{2m-1}$ be the $\tau$-net given by Lemma \ref{lem:net} with $D=2m$.
For any $x\in\mathbb{S}^{2m-1}$, there exists $\bar x\in\mathcal{N}_\tau$ with $\|x-\bar x\|\leq\tau$.
Since $R_n$ is symmetric, $x^TR_nx-\bar x^TR_n\bar x=(x-\bar x)^TR_n(x+\bar x)$, and since $\|x+\bar x\|\leq2$, we obtain
\begin{align}\label{eq:net_approx}
    x^TR_nx\geq \bar x^TR_n\bar x-2\tau\|R_n\| .
\end{align}
By Markov's inequality with $\mathbb{E}\|R_n\|\leq Cm$, we have
\begin{align}\label{eq:Rn_upper}
    \mathbb{P}\Big(\|R_n\|>\frac{Cm}{\gamma}\Big)\leq\gamma .
\end{align}
We now define the events
\begin{align*}
    \mathcal{A}_n\triangleq\big\{\bar x^TR_n\bar x>2\lambda_0\ \text{for all}\ \bar x\in\mathcal{N}_\tau\big\},\qquad
    \mathcal{B}_n\triangleq\Big\{\|R_n\|\leq\frac{Cm}{\gamma}\Big\},
\end{align*}
and denote their complements by $\mathcal{A}_n^c$ and $\mathcal{B}_n^c$, respectively.
On the event $\mathcal{A}_n\cap\mathcal{B}_n$, it follows from \eqref{eq:net_approx} and the choice of $\tau$ that $x^TR_nx>2\lambda_0-2\tau Cm/\gamma=\lambda_0$ for all $x\in\mathbb{S}^{2m-1}$, and hence $\lambda_{\min}(R_n)\geq\lambda_0$.
Therefore,
\begin{align*}
    \mathbb{P}\big(\lambda_{\min}(R_n)<\lambda_0\big)\leq\mathbb{P}(\mathcal{A}_n^c)+\mathbb{P}(\mathcal{B}_n^c).
\end{align*}
Since $\mathcal{N}_\tau$ contains at most $(1+2/\tau)^{2m}$ points, we bound $\mathbb{P}(\mathcal{A}_n^c)$ by the pointwise bound \eqref{eq:pointwise} and the union bound, and $\mathbb{P}(\mathcal{B}_n^c)$ by \eqref{eq:Rn_upper}, which gives, for all $n\geq2b$,
\begin{align*}
    \mathbb{P}\big(\lambda_{\min}(R_n)<\lambda_0\big)
    \leq\Big(1+\frac{4Cm}{\gamma \lambda_0}\Big)^{2m}\exp\Big(-\frac{p^2}{32(1+\ell_0)}\,\frac{n}{m}\Big)+\gamma .
\end{align*}
It remains to show that the first term on the right-hand side vanishes as $n\rightarrow\infty$.
Since $1+4Cm/(\gamma \lambda_0)\leq m(1+4C/(\gamma \lambda_0))$, the logarithm of the first term is bounded above by
\begin{align*}
    \frac{n}{m}\bigg[\frac{2m^2\log m}{n}+\frac{2m^2}{n}\log\Big(1+\frac{4C}{\gamma \lambda_0}\Big)-\frac{p^2}{32(1+\ell_0)}\bigg].
\end{align*}
Condition $m^2\log m/n\rightarrow0$ implies that the bracketed expression converges to $-p^2/(32(1+\ell_0))$ as $n\rightarrow\infty$.
Moreover, $m/n\leq m^2/n\rightarrow0$, hence $n/m\rightarrow\infty$ and the logarithm diverges to $-\infty$. Therefore, $\limsup_{n\rightarrow\infty}\mathbb{P}(\lambda_{\min}(R_n)<\lambda_0)\leq\gamma$.
Since $\gamma\in(0,1)$ is arbitrary and $\lambda_0$ does not depend on $\gamma$, we conclude that $\mathbb{P}(\lambda_{\min}(R_n)<\lambda_0)\rightarrow0$ as $n\rightarrow\infty$.
This completes the proof.\hfill$\square$

\subsection*{A.2 Proof of Theorem \ref{thm:rate}}

To prove Theorem \ref{thm:rate}, we use the constant $\lambda_0$ defined in the proof of Lemma \ref{lem:pe}, for which Lemma \ref{lem:pe} holds.
We first bound the estimation error on the event $\mathcal{E}_n\triangleq\{\lambda_{\min}(R_n)\geq \lambda_0\}$, next derive second-moment bounds for the noise and truncation terms appearing in this bound, and finally combine them to establish the convergence rate in probability.

Let us define
\begin{align*}
    \Delta_{n,m}\triangleq\widehat{\theta}_{n,m}^{vw}-\theta_m^{vw,o},\qquad
    \psi_n\triangleq\frac1n\sum_{t=1}^{n}\varphi_m(t)\varepsilon(t),\qquad
    \chi_n\triangleq\frac1n\sum_{t=1}^{n}\varphi_m(t)\eta_m(t).
\end{align*}
On $\mathcal{E}_n$, $R_n$ is nonsingular, $R_n^{\dagger}=R_n^{-1}$.
Multiplying \eqref{eq:trunc} by $\varphi_m(t)$, averaging over $t=1,\cdots,n$, and using \eqref{eq:ls}, we obtain $R_n\Delta_{n,m}=\psi_n+\chi_n$, and hence
\begin{align}\label{eq:normal}
    \Delta_{n,m}^TR_n\Delta_{n,m}=\Delta_{n,m}^T\psi_n+\Delta_{n,m}^T\chi_n .
\end{align}
Let $\alpha_n\triangleq(\Delta_{n,m}^TR_n\Delta_{n,m})^{1/2}$.
On $\mathcal{E}_n$, we have $\alpha_n^2\geq \lambda_0\|\Delta_{n,m}\|^2$, or equivalently $\|\Delta_{n,m}\|\leq\alpha_n/\sqrt{\lambda_0}$.
We now bound the two terms on the right-hand side of \eqref{eq:normal}.
For the first term, $\Delta_{n,m}^T\psi_n\leq\|\Delta_{n,m}\|\,\|\psi_n\|\leq\alpha_n\|\psi_n\|/\sqrt{\lambda_0}$.
For the second term, the Cauchy--Schwarz inequality yields
\begin{align*}
    \Delta_{n,m}^T\chi_n&=\frac1n\sum_{t=1}^{n}\big(\Delta_{n,m}^T\varphi_m(t)\big)\eta_m(t)\\
    &\leq\Big(\frac1n\sum_{t=1}^{n}\big(\Delta_{n,m}^T\varphi_m(t)\big)^2\Big)^{1/2}\Big(\frac1n\sum_{t=1}^{n}\eta_m(t)^2\Big)^{1/2}
    =\alpha_n\Big(\frac1n\sum_{t=1}^{n}\eta_m(t)^2\Big)^{1/2}.
\end{align*}
Substituting these two bounds into \eqref{eq:normal} gives that on $\mathcal{E}_n$,
\begin{align*}
    \alpha_n\leq\frac{1}{\sqrt{\lambda_0}}\|\psi_n\|+\Big(\frac1n\sum_{t=1}^{n}\eta_m(t)^2\Big)^{1/2}.
\end{align*}
Together with $\|\Delta_{n,m}\|\leq\alpha_n/\sqrt{\lambda_0}$, this shows that, on $\mathcal{E}_n$,
\begin{align}\label{eq:key}
    \big\|\widehat{\theta}_{n,m}^{vw}-\theta_m^{vw,o}\big\|
    \leq\frac{1}{\lambda_0}\|\psi_n\|+\frac{1}{\sqrt{\lambda_0}}\Big(\frac1n\sum_{t=1}^{n}\eta_m(t)^2\Big)^{1/2}.
\end{align}
We next bound the second moments of the two terms on the right-hand side.

For the noise term $\psi_n$, by Lemma \ref{lem:closedloop}(iii), $\varphi_m(t)$ is $\mathcal{G}_{t-1}$-measurable.
It follows from Assumption \ref{assum_e} that $\mathbb{E}[\|\varphi_m(t)\varepsilon(t)\|^2\mid\mathcal{G}_{t-1}]=\sigma^2\|\varphi_m(t)\|^2$, hence $\mathbb{E}\|\varphi_m(t)\varepsilon(t)\|^2=\sigma^2\,\mathbb{E}\|\varphi_m(t)\|^2$.
Moreover, for any integers $1\leq t'<t$, the random variable $\varepsilon(t')\varphi_m(t')^T\varphi_m(t)$ is $\mathcal{G}_{t-1}$-measurable, and its product with $\varepsilon(t)$ is integrable by the Cauchy--Schwarz inequality since $\varphi_m(t')\varepsilon(t')$ and $\varphi_m(t)\varepsilon(t)$ are square integrable; thus,
\begin{align*}
    \mathbb{E}\big[\varepsilon(t')\varphi_m(t')^T\varphi_m(t)\varepsilon(t)\big]
    =\mathbb{E}\Big[\varepsilon(t')\varphi_m(t')^T\varphi_m(t)\,\mathbb{E}\big[\varepsilon(t)\mid\mathcal{G}_{t-1}\big]\Big]=0 .
\end{align*}
All cross terms in $\mathbb{E}\|\psi_n\|^2$ therefore vanish, and applying Lemma \ref{lem:closedloop}(iii) yields
\begin{align}\label{eq:noise_moment}
    \mathbb{E}\|\psi_n\|^2=\frac{\sigma^2}{n^2}\sum_{t=1}^{n}\mathbb{E}\|\varphi_m(t)\|^2\leq C\,\frac{m}{n}\leq C\kappa_n^2 .
\end{align}
For the truncation term, we have $\eta_m(t)=0$ for $1\leq t\leq m+1$ since all signals are zero for $t\leq0$.
For $t>m+1$, substituting \eqref{eq:H} into \eqref{eq:trunc} and interchanging the order of summation over the finite index set $m+1\leq k\leq\ell\leq t-1$, we obtain
\begin{align*}
    \eta_m(t)&=-\sum_{k=m+1}^{\infty}v_k^oy(t-k)+\sum_{k=m+1}^{\infty}w_k^ou(t-k)
    =\sum_{k=m+1}^{t-1}[v_k^o\ w_k^o]\sum_{\ell=k}^{t-1}H_{\ell-k}\begin{bmatrix}\nu(t-\ell)\\ \varepsilon(t-\ell)\end{bmatrix}\\
    &=\sum_{\ell=m+1}^{t-1}\left(\sum_{k=m+1}^{\ell}[v_k^o\ w_k^o]H_{\ell-k}\right)\begin{bmatrix}\nu(t-\ell)\\ \varepsilon(t-\ell)\end{bmatrix}.
\end{align*}
Since $\{[\nu(s),\varepsilon(s)]^T\}$ is a martingale difference sequence with respect to $\{\mathcal{G}_s\}$ by Lemma \ref{lem:closedloop}(iv), the cross terms in $\mathbb{E}[\eta_m(t)^2]$ vanish.
Setting $j=\ell-k$, we have
\begin{align*}
    \mathbb{E}[\eta_m(t)^2]&=\sum_{\ell=m+1}^{t-1}\mathbb{E}\Bigg[\bigg(\Big(\sum_{k=m+1}^{\ell}[v_k^o\ w_k^o]H_{\ell-k}\Big)\begin{bmatrix}\nu(t-\ell)\\ \varepsilon(t-\ell)\end{bmatrix}\bigg)^2\Bigg]\\
    &\leq C\sum_{\ell=m+1}^{t-1}\left\|\sum_{k=m+1}^{\ell}H_{\ell-k}^T\begin{bmatrix}v_k^o\\ w_k^o\end{bmatrix}\right\|^2
    =C\sum_{\ell=m+1}^{t-1}\left\|\sum_{j=0}^{t-m-2}H_{j}^T\begin{bmatrix}v_{\ell-j}^o\\ w_{\ell-j}^o\end{bmatrix}\mathbf{1}_{\{\ell-j>m\}}\right\|^2.
\end{align*}
Applying Minkowski's inequality yields
\begin{align*}
    \Bigg(\sum_{\ell=m+1}^{t-1}\left\|\sum_{j=0}^{t-m-2}H_{j}^T\begin{bmatrix}v_{\ell-j}^o\\ w_{\ell-j}^o\end{bmatrix}\mathbf{1}_{\{\ell-j>m\}}\right\|^2\Bigg)^{1/2}
    &\leq\sum_{j=0}^{t-m-2}\left(\sum_{\ell=m+1}^{t-1}\left\|H_{j}^T\begin{bmatrix}v_{\ell-j}^o\\ w_{\ell-j}^o\end{bmatrix}\mathbf{1}_{\{\ell-j>m\}}\right\|^2\right)^{1/2}\\
    &\leq\sum_{j=0}^{t-m-2}\|H_j\|\left(\sum_{\ell=m+1+j}^{t-1}(|v_{\ell-j}^o|^2+|w_{\ell-j}^o|^2)\right)^{1/2}\\
    &\leq\|H\|_1\left(\sum_{k=m+1}^{\infty}(|v_k^o|^2+|w_k^o|^2)\right)^{1/2}.
\end{align*}
Combining the above two inequalities with Lemma \ref{lem:closedloop}(ii) and averaging over $t=1,\cdots,n$, we obtain
\begin{align}\label{eq:trunc_moment}
    \mathbb{E}\Big[\frac1n\sum_{t=1}^{n}\eta_m(t)^2\Big]\leq C\sum_{k=m+1}^{\infty}\big(|v_k^o|^2+|w_k^o|^2\big)\leq C\kappa_n^2 .
\end{align}

Finally, we combine \eqref{eq:key}, \eqref{eq:noise_moment}, and \eqref{eq:trunc_moment}.
Let $\Lambda>0$.
If $\|\Delta_{n,m}\|>\Lambda\kappa_n$ on $\mathcal{E}_n$, then by \eqref{eq:key} at least one of the two terms on its right-hand side exceeds $\Lambda\kappa_n/2$.
Applying Markov's inequality together with \eqref{eq:noise_moment} and \eqref{eq:trunc_moment}, we obtain
\begin{align*}
    \mathbb{P}\big(\|\Delta_{n,m}\|>\Lambda\kappa_n\big)
    \leq1-\mathbb{P}(\mathcal{E}_n)+\frac{C}{\Lambda^2}.
\end{align*}
Since $\mathbb{P}(\mathcal{E}_n)\rightarrow1$ by Lemma \ref{lem:pe}, taking the limit superior as $n\rightarrow\infty$ and then letting $\Lambda\rightarrow\infty$ shows that $\|\widehat{\theta}_{n,m}^{vw}-\theta_m^{vw,o}\|=O_p(\kappa_n)$. 

Note that
\begin{align*}
    \|\widehat{\theta}_n^{vw}-\theta^{vw,o}\|^2&=\big\|\widehat{\theta}_{n,m}^{vw}-\theta_m^{vw,o}\big\|^2+\sum_{k=m+1}^{\infty}\big(|v_k^o|^2+|w_k^o|^2\big)\\
    &\leq\big\|\widehat{\theta}_{n,m}^{vw}-\theta_m^{vw,o}\big\|^2+\kappa_n^2 =O_p(\kappa_n^2),
\end{align*} 
which derives $\|\widehat{\theta}_n^{vw}-\theta^{vw,o}\|=O_p(\kappa_n)$. 

Under the additional conditions,
there exists a constant $C>0$ such that $|v_k^o|^2+|w_k^o|^2\leq C\xi^{2k}$ for all $k\geq1$, and hence
\begin{align*}
    \sqrt{\sum_{k=m+1}^{\infty}\big(|v_k^o|^2+|w_k^o|^2\big)}
    \leq\sqrt{C\sum_{k=m+1}^{\infty}\xi^{2k}}
    =\sqrt{\frac{C}{1-\xi^2}}\,\xi^{m+1}
    =O(\xi^m)=O\left(\sqrt{\frac{m}{n}}\right),
\end{align*}
and hence the convergence rates can be sharpened to $O_p\left(\sqrt{\frac{m}{n}}\right)$.

\section*{Appendix B: Lemmas used in the proofs of main results}
\setcounter{lem}{0}
\renewcommand{\thelem}{B\arabic{lem}}

This appendix contains the lemmas used in Appendix A.
Lemmas \ref{lem:closedloop} and \ref{lem:filter} represent the data and the projection $x^T\varphi_m(t)$ in terms of $\nu(t)$ and $\varepsilon(t)$, and Lemma \ref{lem:bmsb_proj} establishes the BMSB condition used in the proof of Lemma \ref{lem:pe}.

\begin{lem}\label{lem:closedloop}
    Suppose that Assumptions \ref{assum_sys}--\ref{assum_e} hold.
    Then the following hold:
    \begin{enumerate}[(i)]
        \item for all $t\geq1$,
              \begin{align}\label{eq:H}
                  \begin{bmatrix}-y(t)\\u(t)\end{bmatrix}
                  =H(q)\begin{bmatrix}\nu(t)\\ \varepsilon(t)\end{bmatrix},
                  \qquad
                  H(q)\triangleq S(q)
                  \begin{bmatrix}
                      -W^o(q)L(q) & -1    \\
                      V^o(q)L(q)  & -K(q)
                  \end{bmatrix}
                  =\sum_{\ell=0}^{\infty}H_\ell q^{-\ell};
              \end{align}
        \item $\|H\|_1<\infty$ and $\lambda_{\min}\big(H(e^{\mathrm{i}\omega})H(e^{\mathrm{i}\omega})^*\big)\geq c$ for all $\omega\in[-\pi,\pi]$;
        \item for all $t\geq1$ and $m\geq1$, $\varphi_m(t)$ is $\mathcal{G}_{t-1}$-measurable, $\mathbb{E}[y(t)^2+u(t)^2]\leq C$, and $\mathbb{E}\|\varphi_m(t)\|^2\leq Cm$;
        \item for all $t\geq1$ and all $\beta_1,\beta_2\in\mathbb{R}$,
              \begin{align}\label{eq:innov}
                  \begin{aligned}
                      &\mathbb{E}\big[\beta_1\nu(t)+\beta_2\varepsilon(t)\mid\mathcal{G}_{t-1}\big]=0,\qquad
                      \mathbb{E}\big[(\beta_1\nu(t)+\beta_2\varepsilon(t))^2\mid\mathcal{G}_{t-1}\big]\geq\min\{\sigma_\nu^2,\sigma^2\}(\beta_1^2+\beta_2^2),\\
                      &\mathbb{E}\big[(\nu(t)^2+\varepsilon(t)^2)^{1+\delta/2}\mid\mathcal{G}_{t-1}\big]\leq C.
                  \end{aligned}
              \end{align}
    \end{enumerate}
\end{lem}

\begin{proof}
We first prove (i).
Substituting \eqref{eq:input} into \eqref{arx} and using \eqref{eq:S}, we have
\begin{align*}
    y(t)=S(q)W^o(q)L(q)\nu(t)+S(q)\varepsilon(t).
\end{align*}
Substituting this expression into \eqref{eq:input} and noting that $1-S(q)W^o(q)K(q)=S(q)V^o(q)$ by \eqref{eq:S}, we have
\begin{align*}
    u(t)=S(q)V^o(q)L(q)\nu(t)-S(q)K(q)\varepsilon(t).
\end{align*}
Thus, \eqref{eq:H} follows.

We next prove (ii).
Since $S(q)$, $V^o(q)$, $W^o(q)$, $K(q)$, and $L(q)$ are stable by Assumptions \ref{assum_sys} and \ref{assum_u}(i), and products of stable filters are stable, we have $\|H\|_1<\infty$.
For the lower bound, it follows from \eqref{eq:H} and \eqref{eq:S} that
\begin{align*}
    \det H(e^{\mathrm{i}\omega})
    =S(e^{\mathrm{i}\omega})^2L(e^{\mathrm{i}\omega})\big[W^o(e^{\mathrm{i}\omega})K(e^{\mathrm{i}\omega})+V^o(e^{\mathrm{i}\omega})\big]
    =S(e^{\mathrm{i}\omega})L(e^{\mathrm{i}\omega}).
\end{align*}
By \eqref{eq:S}, $|S(e^{\mathrm{i}\omega})|^{-1}\leq\|V^o\|_1+\|W^o\|_1\|K\|_1$.
Moreover, $L(e^{\mathrm{i}\omega})$ is continuous and nonvanishing on $[-\pi,\pi]$, hence $\min_{\omega\in[-\pi,\pi]}|L(e^{\mathrm{i}\omega})|>0$.
The product of the two eigenvalues of $H(e^{\mathrm{i}\omega})H(e^{\mathrm{i}\omega})^*$ is $|\det H(e^{\mathrm{i}\omega})|^2$, and the larger one is $\|H(e^{\mathrm{i}\omega})\|^2\leq\|H\|_1^2$.
Therefore, for all $\omega\in[-\pi,\pi]$,
\begin{align*}
    \lambda_{\min}\big(H(e^{\mathrm{i}\omega})H(e^{\mathrm{i}\omega})^*\big)
    =\frac{|\det H(e^{\mathrm{i}\omega})|^2}{\|H(e^{\mathrm{i}\omega})\|^2}
    \geq\bigg(\frac{\min_{\omega\in[-\pi,\pi]}|L(e^{\mathrm{i}\omega})|}{(\|V^o\|_1+\|W^o\|_1\|K\|_1)\|H\|_1}\bigg)^2>0 .
\end{align*}

We now prove (iii).
By (i), $y(t)$ and $u(t)$ are $\mathcal{G}_t$-measurable, and thus $\varphi_m(t)$ is $\mathcal{G}_{t-1}$-measurable.
By Assumptions \ref{assum_u}(ii) and \ref{assum_e} and Jensen's inequality, $\mathbb{E}[\nu(t)^2+\varepsilon(t)^2]\leq C$ for all $t\geq1$.
Applying Minkowski's inequality to \eqref{eq:H} yields
\begin{align*}
    \big(\mathbb{E}[y(t)^2+u(t)^2]\big)^{1/2}\leq\sum_{\ell=0}^{\infty}\|H_\ell\|\big(\mathbb{E}[\nu(t-\ell)^2+\varepsilon(t-\ell)^2]\big)^{1/2}\leq C\|H\|_1 .
\end{align*}
Summing $\mathbb{E}[y(t-k)^2+u(t-k)^2]\leq C$ over $k=1,\cdots,m$ gives $\mathbb{E}\|\varphi_m(t)\|^2\leq Cm$.

Finally, we prove (iv).
The first equality in \eqref{eq:innov} follows from Assumptions \ref{assum_u}(ii) and \ref{assum_e}.
Since $\mathbb{E}[\nu(t)\varepsilon(t)\mid\mathcal{G}_{t-1}]=0$, we have
\begin{align*}
    \mathbb{E}\big[(\beta_1\nu(t)+\beta_2\varepsilon(t))^2\mid\mathcal{G}_{t-1}\big]
    =\beta_1^2\,\mathbb{E}\big[\nu(t)^2\mid\mathcal{G}_{t-1}\big]+\beta_2^2\sigma^2
    \geq\min\{\sigma_\nu^2,\sigma^2\}(\beta_1^2+\beta_2^2).
\end{align*}
The last bound in \eqref{eq:innov} follows from the inequality $(\nu(t)^2+\varepsilon(t)^2)^{1+\delta/2}\leq2^{\delta/2}(|\nu(t)|^{2+\delta}+|\varepsilon(t)|^{2+\delta})$ and Assumptions \ref{assum_u}(ii) and \ref{assum_e}.
This completes the proof.
\end{proof}

We now apply Lemma \ref{lem:closedloop} to the linear predictor $x^T\varphi_m(t)$.
For $x=[x_1,\cdots,x_{2m}]^T\in\mathbb{S}^{2m-1}$, let $x_{(k)}\triangleq[x_k,x_{m+k}]^T$ for $1\leq k\leq m$ and $x_{(k)}\triangleq0$ for all other integers $k$, hence
\begin{align}\label{eq:proj_z}
    x^T\varphi_m(t)=\sum_{k=1}^{m}x_{(k)}^T\begin{bmatrix}-y(t-k)\\u(t-k)\end{bmatrix},\qquad\sum_{k=1}^{m}\|x_{(k)}\|^2=1.
\end{align}

\begin{lem}\label{lem:filter}
    Suppose that Assumptions \ref{assum_sys}--\ref{assum_e} hold, set $H_\ell\triangleq0$ for $\ell<0$, and define
    \begin{align*}
        g_\ell(x)\triangleq\sum_{k=1}^{m}H_{\ell-k}^Tx_{(k)}\in\mathbb{R}^2,\qquad\ell\geq1,
    \end{align*}
    with entries $g_{\ell,1}(x)$ and $g_{\ell,2}(x)$.
    Then, for all $m\geq1$ and $x\in\mathbb{S}^{2m-1}$, the following hold:
    \begin{enumerate}[(i)]
        \item $x^T\varphi_m(t)=\sum_{\ell=1}^{t-1}\big(g_{\ell,1}(x)\nu(t-\ell)+g_{\ell,2}(x)\varepsilon(t-\ell)\big)$ for all $t\geq1$;
        \item $c\leq\sum_{\ell=1}^{\infty}\|g_\ell(x)\|^2\leq\|H\|_1^2$;
        \item $\sum_{\ell>m+j}\|g_\ell(x)\|^2\leq\big(\sum_{\ell>j}\|H_\ell\|\big)^2$ for every integer $j\geq0$.
    \end{enumerate}
\end{lem}

\begin{proof}
To prove (i), substituting \eqref{eq:H} into \eqref{eq:proj_z} and interchanging the order of summation, we have
\begin{align*}
    x^T\varphi_m(t)
    =\sum_{k=1}^{m}x_{(k)}^T\sum_{\ell=k}^{\infty}H_{\ell-k}\begin{bmatrix}\nu(t-\ell)\\ \varepsilon(t-\ell)\end{bmatrix}
    =\sum_{\ell=1}^{\infty}g_\ell(x)^T\begin{bmatrix}\nu(t-\ell)\\ \varepsilon(t-\ell)\end{bmatrix},
\end{align*}
where the terms with $\ell\geq t$ vanish since all signals are zero for $t\leq0$.

To prove (ii), let $F_x(\omega)\triangleq\sum_{k=1}^{m}x_{(k)}e^{-\mathrm{i}k\omega}$.
Since $\|H\|_1<\infty$, the sequence $\{g_\ell(x)\}_{\ell\geq1}$ is absolutely summable, and it follows from the definition of $g_\ell(x)$ that
\begin{align*}
    \sum_{\ell=1}^{\infty}g_\ell(x)^Te^{-\mathrm{i}\ell\omega}=F_x(\omega)^TH(e^{\mathrm{i}\omega}).
\end{align*}
By Parseval's identity and \eqref{eq:proj_z}, we have
\begin{align*}
    \sum_{\ell=1}^{\infty}\|g_\ell(x)\|^2=\frac{1}{2\pi}\int_{-\pi}^{\pi}\big\|F_x(\omega)^TH(e^{\mathrm{i}\omega})\big\|^2d\omega,
    \qquad
    \frac{1}{2\pi}\int_{-\pi}^{\pi}\|F_x(\omega)\|^2d\omega=1.
\end{align*}
Moreover, Lemma \ref{lem:closedloop}(ii) implies that, for all $\omega\in[-\pi,\pi]$,
\begin{align*}
    c\|F_x(\omega)\|^2\leq\big\|F_x(\omega)^TH(e^{\mathrm{i}\omega})\big\|^2\leq\|H\|_1^2\|F_x(\omega)\|^2 .
\end{align*}
Integrating over $[-\pi,\pi]$ yields (ii).

To prove (iii), note that $\ell-k>j$ for all $\ell>m+j$ and $1\leq k\leq m$, hence $g_\ell(x)=\sum_{\ell'>j}H_{\ell'}^Tx_{(\ell-\ell')}$ for $\ell>m+j$.
By Minkowski's inequality and \eqref{eq:proj_z}, we have
\begin{align*}
    \Big(\sum_{\ell=m+j+1}^{\infty}\|g_\ell(x)\|^2\Big)^{1/2}
    \leq\sum_{\ell'=j+1}^{\infty}\|H_{\ell'}\|\Big(\sum_{\ell=m+j+1}^{\infty}\|x_{(\ell-\ell')}\|^2\Big)^{1/2}
    \leq\sum_{\ell'=j+1}^{\infty}\|H_{\ell'}\| .
\end{align*}
This completes the proof.
\end{proof}

\begin{lem}\label{lem:bmsb_proj}
    Suppose that Assumptions \ref{assum_sys}--\ref{assum_e} hold.
    Then there exist an integer $\ell_0\geq0$ and constants $a>0$ and $p\in(0,1]$ such that, for all $m\geq1$ and $x\in\mathbb{S}^{2m-1}$, the process $\{x^T\varphi_m(t)\}_{t\geq1}$ satisfies the $(b,a,p)$-BMSB condition in Definition \ref{def:bmsb} with respect to $\{\mathcal{G}_t\}_{t\geq0}$, with $b=2(m+\ell_0)$.
\end{lem}

\begin{proof}
By Lemma \ref{lem:filter}(ii) and $\|H\|_1<\infty$, we can choose an integer $\ell_0\geq0$, independent of $m$ and $x$, such that $\big(\sum_{\ell>\ell_0}\|H_\ell\|\big)^2\leq\frac12\sum_{\ell=1}^{\infty}\|g_\ell(x)\|^2$ for all $m\geq1$ and $x\in\mathbb{S}^{2m-1}$.
It then follows from Lemma \ref{lem:filter}(ii) and (iii) that
\begin{align}\label{eq:g_lower}
    \sum_{\ell=1}^{m+\ell_0}\|g_\ell(x)\|^2\geq\frac12\sum_{\ell=1}^{\infty}\|g_\ell(x)\|^2\geq c.
\end{align}

By Lemma \ref{lem:closedloop}(iii), $x^T\varphi_m(t)$ is $\mathcal{G}_t$-measurable.
Since half of the indices $h=1,\cdots,b$ satisfy $h>m+\ell_0$, it suffices to find constants $a>0$ and $p\in(0,1/2]$, independent of $m$, $x$, $s$, and $h$, such that
\begin{align}\label{eq:half_block}
    \mathbb{P}\big(|x^T\varphi_m(s+h)|\geq a\mid\mathcal{G}_s\big)\geq2p,\qquad s\geq0,\quad m+\ell_0<h\leq b.
\end{align}

By Lemma \ref{lem:filter}(i), $x^T\varphi_m(s+h)$ is the sum of $g_{\ell,1}(x)\nu(s+h-\ell)+g_{\ell,2}(x)\varepsilon(s+h-\ell)$ over $1\leq\ell\leq s+h-1$.
The terms with $\ell\geq h$ are $\mathcal{G}_s$-measurable, while the terms with $\ell<h$ have zero conditional mean given $\mathcal{G}_s$ by \eqref{eq:innov}.
Hence, we have
\begin{align}\label{eq:fresh}
    x^T\varphi_m(s+h)-\mathbb{E}\big[x^T\varphi_m(s+h)\mid\mathcal{G}_s\big]
    =\sum_{\ell=1}^{h-1}\big(g_{\ell,1}(x)\nu(s+h-\ell)+g_{\ell,2}(x)\varepsilon(s+h-\ell)\big).
\end{align}
To prove \eqref{eq:half_block}, we apply Lemma \ref{lem:smallball} with $\mathcal{H}=\mathcal{G}_s$, $\mu=\mathbb{E}[x^T\varphi_m(s+h)\mid\mathcal{G}_s]$, and $\zeta=x^T\varphi_m(s+h)-\mathbb{E}[x^T\varphi_m(s+h)\mid\mathcal{G}_s]$, hence $\mu+\zeta=x^T\varphi_m(s+h)$.
Clearly, $\mu$ is $\mathcal{G}_s$-measurable and $\mathbb{E}[\zeta\mid\mathcal{G}_s]=0$, and $\mathbb{E}|\mu|^{2+\delta}<\infty$ follows from \eqref{eq:innov}.
Suppose that there exist constants $c_\zeta>0$ and $C_\zeta>0$, independent of $m$, $x$, $s$, and $h$, such that
\begin{align}\label{eq:zeta_cond}
    \mathbb{E}[\zeta^2\mid\mathcal{G}_s]\geq c_\zeta,\qquad
    \mathbb{E}\big[|\zeta|^{2+\delta}\mid\mathcal{G}_s\big]\leq C_\zeta .
\end{align}
Then Lemma \ref{lem:smallball} gives
\begin{align*}
    \mathbb{P}\big(|x^T\varphi_m(s+h)|\geq\sqrt{c_\zeta/2}\mid\mathcal{G}_s\big)
    \geq\bigg[2^{2+3\delta/2}\bigg(1+\frac{C_\zeta}{c_\zeta^{1+\delta/2}}\bigg)\bigg]^{-2/\delta},
\end{align*}
which is \eqref{eq:half_block} with $a=\sqrt{c_\zeta/2}$ and $2p$ equal to the right-hand side.
Therefore, it remains to verify \eqref{eq:zeta_cond}.

By \eqref{eq:innov}, the summands in \eqref{eq:fresh}, arranged in increasing order of time, form a martingale difference sequence with respect to $\mathcal{G}_s,\cdots,\mathcal{G}_{s+h-1}$ and have finite $(2+\delta)$-th moments.
Thus, the cross terms vanish in the conditional second moment, and it follows from \eqref{eq:innov}, \eqref{eq:g_lower}, and $h-1\geq m+\ell_0$ that
\begin{align*}
    \mathbb{E}[\zeta^2\mid\mathcal{G}_s]
    \geq\min\{\sigma_\nu^2,\sigma^2\}\sum_{\ell=1}^{h-1}\|g_\ell(x)\|^2\geq c.
\end{align*}
Moreover, by the Cauchy--Schwarz inequality, the squared $\ell$-th summand in \eqref{eq:fresh} is bounded above by $\|g_\ell(x)\|^2(\nu(s+h-\ell)^2+\varepsilon(s+h-\ell)^2)$.
Applying Lemma \ref{lem:moment} with $\rho=2+\delta$ and Minkowski's inequality for the conditional expectation given $\mathcal{G}_s$, we have
\begin{align*}
    \Big(\mathbb{E}\big[|\zeta|^{2+\delta}\mid\mathcal{G}_s\big]\Big)^{\frac{2}{2+\delta}}
    &\leq C\sum_{\ell=1}^{h-1}\|g_\ell(x)\|^2\Big(\mathbb{E}\Big[\big(\nu(s+h-\ell)^2+\varepsilon(s+h-\ell)^2\big)^{1+\delta/2}\ \Big|\ \mathcal{G}_s\Big]\Big)^{\frac{2}{2+\delta}}\\
    &\leq C\sum_{\ell=1}^{h-1}\|g_\ell(x)\|^2\leq C\|H\|_1^2,
\end{align*}
where the last two inequalities follow from \eqref{eq:innov} and Lemma \ref{lem:filter}(ii), respectively.
Since the constants in these two bounds do not depend on $m$, $x$, $s$, or $h$, \eqref{eq:zeta_cond} holds.
This completes the proof.
\end{proof}

\section*{Appendix C: Auxiliary results}
\setcounter{lem}{0}
\renewcommand{\thelem}{C\arabic{lem}}

This appendix collects the auxiliary results used in Appendices A and B.
Lemmas \ref{lem:bmsb}--\ref{lem:holder} are quoted from the literature, while Lemmas \ref{lem:moment} and \ref{lem:smallball} are conditional versions of Burkholder's inequality and the Paley--Zygmund inequality, respectively, and their proofs are provided.

\begin{lem}[\cite{simchowitz2018}, Proposition 2.5]\label{lem:bmsb}
    Suppose that $\{Z_t\}_{t\geq1}$ satisfies the $(b,a,p)$-BMSB condition in Definition \ref{def:bmsb}.
    Then, for every integer $n\geq1$, we have
    \begin{align*}
        \mathbb{P}\Big(\sum_{t=1}^{n}Z_t^2\leq\frac{a^2p^2}{8}\,b\Big\lfloor\frac{n}{b}\Big\rfloor\Big)
        \leq\exp\Big(-\frac{p^2}{8}\Big\lfloor\frac{n}{b}\Big\rfloor\Big).
    \end{align*}
\end{lem}

\begin{lem}[\cite{Vershynin2018}, Corollary 4.2.13]\label{lem:net}
    For every integer $D\geq1$ and every $\tau>0$, there exists a $\tau$-net $\mathcal{N}_\tau$ of $\mathbb{S}^{D-1}$, as defined in Definition \ref{def:net}, with at most $(1+2/\tau)^D$ elements.
\end{lem}

\begin{lem}[Burkholder's inequality; \cite{Chow1997}, Theorem 11.2.1, page 414]\label{lem:burkholder}
    Let $\rho\in(1,\infty)$, and let $\{d_r\}_{r=1}^{J}$ be a martingale difference sequence of integrable random variables with respect to a filtration $\{\mathcal{F}_{r}\}_{r=0}^{J}$.
    Then we have
    \begin{align*}
        \mathbb{E}\bigg[\Big|\sum_{r=1}^{J}d_r\Big|^{\rho}\bigg]\leq C_\rho\,\mathbb{E}\bigg[\Big(\sum_{r=1}^{J}d_r^2\Big)^{\rho/2}\bigg],\qquad\text{with}\qquad
        C_\rho=\Big(\frac{18\rho^{3/2}}{(\rho-1)^{1/2}}\Big)^{\rho}.
    \end{align*}
\end{lem}

\begin{lem}[Conditional H\"older's inequality; \cite{Chow1997}, Theorem 7.2.4, page 227]\label{lem:holder}
    Let $X$ and $Y$ be random variables, let $\mathcal{H}$ be a $\sigma$-algebra, and let $\rho,\rho'\in(1,\infty)$ with $1/\rho+1/\rho'=1$.
    Then we have
    \begin{align*}
        \mathbb{E}\big[|XY|\mid\mathcal{H}\big]\leq\big(\mathbb{E}\big[|X|^{\rho}\mid\mathcal{H}\big]\big)^{1/\rho}\big(\mathbb{E}\big[|Y|^{\rho'}\mid\mathcal{H}\big]\big)^{1/\rho'}\qquad\text{almost surely.}
    \end{align*}
\end{lem}

\begin{lem}\label{lem:moment}
    Let $\rho\in(1,\infty)$, and let $\{d_r\}_{r=1}^{J}$ be a martingale difference sequence with respect to a filtration $\{\mathcal{F}_r\}_{r=0}^{J}$ such that $\mathbb{E}|d_r|^{\rho}<\infty$ for $r=1,\cdots,J$.
    Then we have
    \begin{align*}
        \mathbb{E}\bigg[\Big|\sum_{r=1}^{J}d_r\Big|^{\rho}\ \bigg|\ \mathcal{F}_0\bigg]
        \leq C_\rho\,\mathbb{E}\bigg[\Big(\sum_{r=1}^{J}d_r^2\Big)^{\rho/2}\ \bigg|\ \mathcal{F}_0\bigg]\qquad\text{almost surely,}
    \end{align*}
    where $C_\rho$ is the constant in Lemma \ref{lem:burkholder}.
\end{lem}

\begin{proof}
This result is a conditional version of Lemma \ref{lem:burkholder}.
Denote $U_1\triangleq|\sum_{r=1}^{J}d_r|^{\rho}$ and $U_2\triangleq(\sum_{r=1}^{J}d_r^2)^{\rho/2}$, both of which are integrable since $\mathbb{E}|d_r|^{\rho}<\infty$.
For any event $E\in\mathcal{F}_0$, the indicator $\mathbf{1}_E$ is $\mathcal{F}_{r-1}$-measurable for all $r\geq1$, and thus $\{\mathbf{1}_Ed_r\}_{r=1}^{J}$ is also a martingale difference sequence with respect to $\{\mathcal{F}_r\}_{r=0}^{J}$.
Applying Lemma \ref{lem:burkholder} to this sequence yields
\begin{align*}
    \mathbb{E}\big[\mathbf{1}_E\,\mathbb{E}[U_1\mid\mathcal{F}_0]\big]=\mathbb{E}[\mathbf{1}_EU_1]\leq C_\rho\,\mathbb{E}[\mathbf{1}_EU_2]=\mathbb{E}\big[\mathbf{1}_E\,C_\rho\,\mathbb{E}[U_2\mid\mathcal{F}_0]\big].
\end{align*}
Taking $E=\{\mathbb{E}[U_1\mid\mathcal{F}_0]>C_\rho\,\mathbb{E}[U_2\mid\mathcal{F}_0]\}$, we conclude that $\mathbb{P}(E)=0$.
This completes the proof.
\end{proof}

\begin{lem}\label{lem:smallball}
    Let $\delta>0$, let $\mathcal{H}$ be a $\sigma$-algebra, let $\mu$ be an $\mathcal{H}$-measurable random variable with $\mathbb{E}|\mu|^{2+\delta}<\infty$, and let $\zeta$ be a random variable such that, for some constants $c_\zeta>0$ and $C_\zeta>0$,
    \begin{align*}
        \mathbb{E}[\zeta\mid\mathcal{H}]=0,\qquad\mathbb{E}[\zeta^2\mid\mathcal{H}]\geq c_\zeta,\qquad\mathbb{E}\big[|\zeta|^{2+\delta}\mid\mathcal{H}\big]\leq C_\zeta.
    \end{align*}
    Then we have
    \begin{align*}
        \mathbb{P}\big(|\mu+\zeta|\geq\sqrt{c_\zeta/2}\mid\mathcal{H}\big)\geq\bigg[2^{2+3\delta/2}\bigg(1+\frac{C_\zeta}{c_\zeta^{1+\delta/2}}\bigg)\bigg]^{-2/\delta}.
    \end{align*}
\end{lem}

\begin{proof}
The proof follows the idea of the Paley--Zygmund inequality \cite[Proposition 3.3.1 and Corollary 3.3.2]{Delapena1999}.
Since $\mu$ is $\mathcal{H}$-measurable and $\mathbb{E}[\zeta\mid\mathcal{H}]=0$, we have
\begin{align}\label{eq:second_lower}
    \mathbb{E}\big[(\mu+\zeta)^2\mid\mathcal{H}\big]=\mu^2+\mathbb{E}[\zeta^2\mid\mathcal{H}]\geq\max\{\mu^2,c_\zeta\}.
\end{align}
When $|\mu+\zeta|<\sqrt{c_\zeta/2}$, it follows from \eqref{eq:second_lower} that $(\mu+\zeta)^2<c_\zeta/2\leq\frac12\mathbb{E}[(\mu+\zeta)^2\mid\mathcal{H}]$.
Thus, at least half of $\mathbb{E}[(\mu+\zeta)^2\mid\mathcal{H}]$ comes from the event $\{|\mu+\zeta|\geq\sqrt{c_\zeta/2}\}$.
Applying Lemma \ref{lem:holder} with $\rho=1+\delta/2$ and $\rho'=(2+\delta)/\delta$, we have
\begin{align*}
    \frac12\mathbb{E}\big[(\mu+\zeta)^2\mid\mathcal{H}\big]
    &\leq\mathbb{E}\big[(\mu+\zeta)^2\mathbf{1}_{\{|\mu+\zeta|\geq\sqrt{c_\zeta/2}\}}\mid\mathcal{H}\big]\\
    &\leq\Big(\mathbb{E}\big[|\mu+\zeta|^{2+\delta}\mid\mathcal{H}\big]\Big)^{\frac{2}{2+\delta}}\Big(\mathbb{P}\big(|\mu+\zeta|\geq\sqrt{c_\zeta/2}\mid\mathcal{H}\big)\Big)^{\frac{\delta}{2+\delta}}.
\end{align*}
Raising both sides to the power $(2+\delta)/\delta$ and rearranging the terms yield
\begin{align}\label{eq:PZ}
    \mathbb{P}\big(|\mu+\zeta|\geq\sqrt{c_\zeta/2}\mid\mathcal{H}\big)
    \geq\bigg(\frac{\big(\frac12\mathbb{E}[(\mu+\zeta)^2\mid\mathcal{H}]\big)^{1+\delta/2}}{\mathbb{E}[|\mu+\zeta|^{2+\delta}\mid\mathcal{H}]}\bigg)^{2/\delta}.
\end{align}

It remains to bound the denominator in \eqref{eq:PZ}.
By the inequality $|\mu+\zeta|^{2+\delta}\leq2^{1+\delta}(|\mu|^{2+\delta}+|\zeta|^{2+\delta})$, we have
\begin{align*}
    \mathbb{E}\big[|\mu+\zeta|^{2+\delta}\mid\mathcal{H}\big]
    \leq2^{1+\delta}\big(|\mu|^{2+\delta}+C_\zeta\big)
    \leq2^{1+\delta}\bigg(1+\frac{C_\zeta}{c_\zeta^{1+\delta/2}}\bigg)\Big(\mathbb{E}\big[(\mu+\zeta)^2\mid\mathcal{H}\big]\Big)^{1+\delta/2},
\end{align*}
where the last inequality holds since both $\mu^2$ and $c_\zeta$ are bounded above by $\mathbb{E}[(\mu+\zeta)^2\mid\mathcal{H}]$ according to \eqref{eq:second_lower}.
Substituting this bound into \eqref{eq:PZ} gives the desired result.
This completes the proof.
\end{proof}

\end{document}